\documentclass[letterpaper, 10 pt, conference]{ieeeconf} 
\IEEEoverridecommandlockouts 

\usepackage{comment}
\usepackage{graphicx} 
\usepackage{tikz}
\usetikzlibrary{positioning,fit,arrows.meta,calc}
\usepackage[utf8]{inputenc}
\usepackage[T1]{fontenc}
\usepackage{amsmath}
\usepackage[long]{optidef}
\usepackage[hidelinks]{hyperref}
\usepackage{siunitx}
\usepackage{amssymb}
\usepackage{booktabs}
\usepackage{bm}
\usepackage{mleftright}
\usepackage{amsfonts}
\usepackage{mathtools}
\usepackage{textcomp}
\usepackage{makecell}
\usepackage{threeparttable}
\usepackage{eso-pic}
\usepackage{cite}

\usepackage{subcaption}
\usepackage{xcolor}
\usepackage{cleveref}
\crefname{figure}{Fig.}{Figs.}
\newtheorem{proposition}{Proposition}
\newtheorem{remark}{Remark}

\definecolor{darkblue}{RGB}{5,43,105}
\definecolor{lightblue}{RGB}{166,201,233}
\definecolor{bluearrow}{RGB}{20,100,135}

\definecolor{darkorange}{RGB}{190,70,10}
\definecolor{lightorange}{RGB}{242,166,123}
\definecolor{orangearrow}{RGB}{235,105,45}

\definecolor{darkgreen}{RGB}{45,120,35}
\tikzset{
    offline/.style={
        draw=darkblue,
        fill=lightblue,
        very thick,
        rounded corners=3mm,
        minimum width=4.1cm,
        minimum height=1.35cm,
        align=center,
        font=\fontsize{19}{21}\selectfont
    },
    online/.style={
        draw=darkorange,
        fill=lightorange,
        very thick,
        rounded corners=3mm,
        minimum width=3.5cm,
        minimum height=1.25cm,
        align=center,
        font=\fontsize{19}{21}\selectfont
    },
    bluearrow/.style={
        -{Latex[length=4mm,width=3mm]},
        draw=bluearrow,
        line width=1.6pt
    },
    orangearrow/.style={
        -{Latex[length=4mm,width=3mm]},
        draw=orangearrow,
        line width=1.6pt
    }
}

\title{\LARGE \bf 
Time-Optimal Autonomous Racing using Economic and Tuned-Tracking Model Predictive Control
}

\author{Matteo Facchino$^{1}$, Christian Friedrich$^{2}$, Amon Lahr$^{2}$, Melanie N. Zeilinger$^{2}$, Mario Zanon$^{1}$,  Andrea Carron$^{2}$
\thanks{$^{1}$M. Facchino and M. Zanon are with the IMT School for Advanced Studies Lucca, Lucca, Italy, (e-mails: \texttt{matteo.facchino@imtlucca.it, mario.zanon@imtlucca.it}). }
\thanks{$^{2}$C. Friedrich, A. Lahr, M. N. Zeilinger and A. Carron are with the Institute for
Dynamic Systems and Control, ETH Zürich, Zürich, Switzerland (e-mails: \texttt{chfriedrich@ethz.ch, amlahr@ethz.ch,
mzeilinger@ethz.ch, carrona@ethz.ch}).}
\thanks{The work of M. Facchino was supported by NCCR Automation, grant agreement 51NF40\_225155 from the Swiss National Science Foundation.
}}

\begin{document}

\AddToShipoutPictureFG*{%
  \AtPageUpperLeft{%
    \put(0,-25){%
      \makebox(\paperwidth,0){%
        \footnotesize\itshape
        This work has been submitted to the IEEE for possible publication.
        Copyright may be transferred without notice, after which this version
        may no longer be accessible.
      }%
    }%
  }%
}

\maketitle
\thispagestyle{empty}
\pagestyle{empty}

\begin{abstract}
Real-time time-optimal control is challenging due to the computational burden of direct time minimization.  
In autonomous racing, practical alternatives such as Model Predictive Contouring Control (MPCC) have shown strong performance, but their cost tuning remains largely heuristic.
In this work, we develop and experimentally validate real-time periodic MPC schemes for time-optimal autonomous racing.
Starting from the minimum-time formulation of a complete multi-lap race, we exploit the approximately repetitive behavior of its optimal solution and describe it through a periodic time-optimal control problem.
The resulting orbit is then used to define an economic MPC and a tracking MPC whose quadratic cost is tuned to make its feedback law locally first-order equivalent to that of the economic MPC. Simulation and hardware experiments on a miniature autonomous racing platform compare the proposed controllers with MPCC, showing real-time feasibility, competitive lap-time performance, and improved lap-time consistency.
\end{abstract}

\section{Introduction}
Model Predictive Control (MPC) has become a widely used strategy for real-time optimization-based control, due to its ability to handle nonlinear systems and constraints. 
In MPC, an optimal control problem is repeatedly solved, based on the current state measurement in a receding-horizon fashion~\cite{rawlings2017model}.  
Economic MPC (EMPC) has emerged as a promising control strategy due to its ability to directly optimize a prescribed performance criterion, unlike standard Tracking MPC (TMPC) formulations, where the cost penalizes deviations from a given reference.

In this work, we investigate the economic problem of time-optimal operations. The time-optimal control problem presents difficulties regarding the computational burden of free-time nonlinear optimal control problems and the indefinite structure of the economic stage cost~\cite{arrizabalaga2026universal}.   
For this reason, surrogate formulations have been adopted to approximate time-optimal behavior for real-time operations. For autonomous racing, \cite{liniger2015optimization} proposed a Model Predictive Contouring Control (MPCC) scheme that maximizes progress along the track while penalizing contouring and lag errors, while \cite{kloeser2020nmpc} developed a path-parametric progress-maximization nonlinear MPC formulation with obstacle avoidance. Similar ideas have also been used for aggressive quadrotor flight: in~\cite{romero2022model}, the authors proposed an MPCC approach for multi-waypoint flight, while \cite{arrizabalaga2022towards} used a path-parametric progress-maximization MPC scheme for time-optimal tunnel following.
More recently, \cite{krinner2024mpcc} extended the MPCC framework for drone racing by incorporating safety constraints, learned residual dynamics, and automatic controller tuning.
These proposed controllers achieved competitive time-optimal performance by replacing the direct time-minimization cost with a progress-maximization cost. 

\begin{figure}[t]
    \centering

    \resizebox{\columnwidth}{!}{%
    \begin{tikzpicture}[x=1cm,y=1cm]


        \node[offline] (tuning) at (3.2,12.4)
            {Tuning\\Procedure};

        \node[offline] (tocp) at (10.7,12.4)
            {PTOCP};

        \draw[
            darkblue,
            dashed,
            line width=1.5pt,
            rounded corners=7mm
        ]
        (0.5,11.1) rectangle (14.4,13.7);

        \node[
            anchor=west,
            text=darkblue,
            font=\fontsize{17}{19}\selectfont
        ] at (0.85,13.9)
        {Offline computations};

        \draw[bluearrow]
        (tocp.west) -- (tuning.east);


        \node[online] (tmpc) at (3.2,8.65) {TMPC};
        \node[online] (empc) at (10.7,8.65) {EMPC};
        \node[online] (mpcc) at (18.2,8.65) {MPCC};

        \draw[
            darkorange,
            dashed,
            line width=1.5pt,
            rounded corners=7mm
        ]
        (0.6,7.25) rectangle (20.3,9.9);

        \node[
            anchor=west,
            text=darkorange,
            font=\fontsize{17}{19}\selectfont
        ] at (1.0,7.05)
        {Online controllers};


        \draw[bluearrow]
        (tuning.south) -- (tmpc.north);

        \draw[bluearrow]
        (tocp.south) -- (tmpc.north);

        \draw[bluearrow]
        (tocp.south) -- (empc.north);

        \draw[bluearrow]
        (tocp.south) -- (mpcc.north);

  
         \node[inner sep=0pt] (track) at (10.9,0.5)
        {
            \includegraphics[
                width=22cm,
                keepaspectratio
            ]{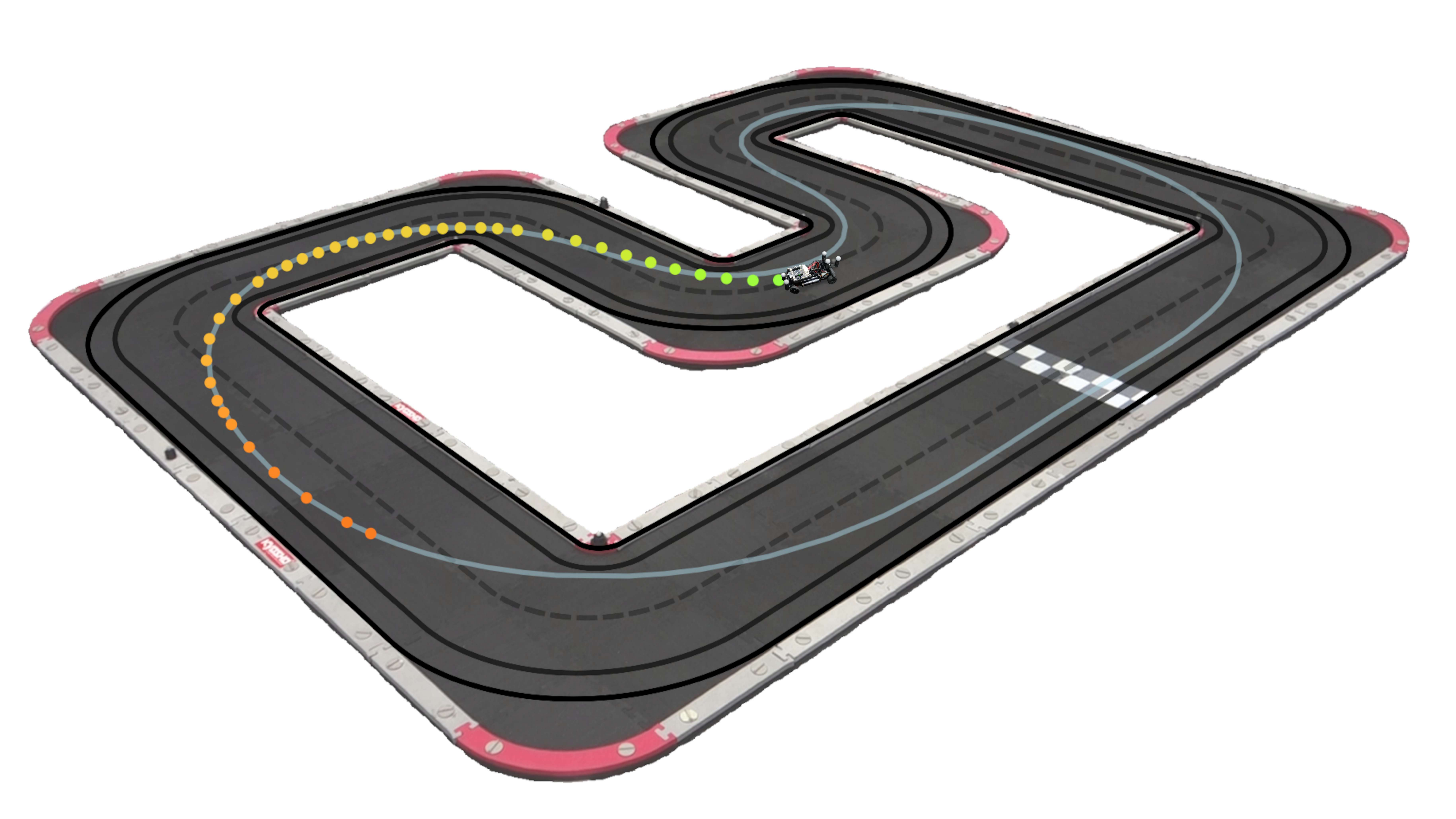}
        };
        
        \draw[
            darkgreen,
            line width=1.6pt,
            rounded corners=10mm
        ]
        (0.15,-5.2) rectangle (21.25,6.05);

        \node[
            anchor=west,
            text=darkgreen,
            font=\fontsize{17}{19}\selectfont
        ] at (0.9,-5.70)
        {Hardware experiments};


        \coordinate (expL) at (10.45,6.0);
        \coordinate (expC) at (10.70,6.0);
        \coordinate (expR) at (10.95,6.0);

        \draw[orangearrow]
        (tmpc.south) -- (expL);

        \draw[orangearrow]
        (empc.south) -- (expC);

        \draw[orangearrow]
        (mpcc.south) -- (expR);

    \end{tikzpicture}%
    }

    \caption{Overview of the proposed workflow. The Periodic Time-Optimal Control Problem (PTOCP) is solved offline. Its solution is directly used by the Economic MPC (EMPC) and Model Predictive Contouring Control (MPCC), while the Tracking MPC (TMPC) additionally relies on an offline tuning procedure. The resulting controllers are validated experimentally on a miniature autonomous racing platform. The periodic time-optimal orbit (blue line) and the online MPC predicted trajectory (multi-color dots) are overlaid on the experimental track. The colored dots represent the MPC-predicted positions, with the dot color encoding the predicted longitudinal velocity at each corresponding stage. }
    \label{fig:control_architecture}
\end{figure}

However, the performance of these surrogate methods depends on the selection of the cost weights. In practice, these weights are often chosen manually or tuned through data-driven methods, such as Bayesian optimization~\cite{frohlich2021model}, rather than being derived from a direct time-optimal economic MPC formulation. 
Going toward time minimization, work~\cite{verschueren2016time} proposes an economic time-optimal nonlinear MPC scheme 
where, using a spatial reformulation of the system dynamics, time is treated as a state, and the prediction horizon is fixed in space. This makes track constraints particularly convenient to impose, but, at the same time, this approach relies on a path-parametric model and on the validity of the spatial transformation, e.g., forward motion along the path.

The main contribution of this work is the design and experimental validation of real-time MPC schemes for time-optimal autonomous racing.
Starting from a long-horizon minimum-time description of a complete racing task, we introduce a periodic formulation that captures the repetitive operating behavior of the system through a single-period time-optimal control problem. Unlike~\cite{verschueren2016time}, our approach uses a formulation in the time-domain for a discrete-time system with variable stage duration. We compute offline the periodic time-optimal orbit along the considered closed track, and we use it to define an EMPC and a TMPC scheme. 
In the EMPC, the stage cost directly encodes the performance objective of minimizing the lap time. 
As discussed in~\cite{romero2022model,arrizabalaga2026universal}, time-optimal trajectories can be fragile when used as references for online tracking controllers, since disturbances or model mismatches can cause deviations from the nominal trajectory, after which the
remaining reference is generally no longer time-optimal from the
perturbed state.
Our formulation shows that, considering a periodic optimal solution, it is possible to accurately track the time-optimal orbit if the TMPC is accurately tuned to locally reproduce the EMPC feedback law around the optimal orbit. Works~\cite{zanon2016tracking,zanon2017periodic} have developed tuning procedures to define a positive-definite tracking MPC formulation that is locally equivalent to a given economic MPC scheme. 
These tuned tracking schemes are appealing because they aim to recover the performance of an economic controller while retaining the stability guarantees and computational efficiency of a positive-definite tracking MPC formulation.
We compare the EMPC and the tuned TMPC with an MPCC scheme, in both simulation and hardware experiments using a miniature-scale autonomous vehicle. An overview of the proposed framework is shown in \cref{fig:control_architecture}.

The remainder of the work is organized as follows. 
Section~\ref{sec:time_opt_general}
introduces the long-horizon minimum-time formulation
and motivates its reduction to a periodic operating behavior. Section~\ref{sec:time_opt_per} develops the periodic MPC formulations, and Section~\ref{sec:aut_racing} presents their implementation and experimental validation.

\subsubsection*{Notation}
The set of integers between \(a\) and \(b\) is denoted by \(\mathbb{I}_a^b\). 
Throughout the paper, \(i\) denotes the closed-loop MPC iteration, \(j\) indexes the offline computed optimal trajectories, and \(k\) denotes the prediction stage index of the online MPC problems. 
For any predicted quantity \(\xi\), \(\xi_{k|i}\) denotes its value at prediction stage \(k\) in the MPC problem solved at closed-loop iteration \(i\).
For any integer \(a\), let \( [a]_P := a \bmod P \in \mathbb I_0^{P-1} \).

\section{Long-Horizon Time-Optimal Racing Formulation}
\label{sec:time_opt_general}
We formulate the full-race time-optimal control problem for a generic nonlinear system described through a \emph{variable-step discrete-time representation}, obtained by discretizing a given continuous-time model with a variable stage duration \(T(i)>0\):
\begin{equation}
    z(i+1) = f(z(i), u(i), T(i)),
    \label{eqn:system_dt}
\end{equation}
where \(i\) is the discrete-time index, \(z \in\mathbb{R}^{n_z}\) is the state vector, \(u \in\mathbb{R}^{n_u}\) is the control input vector, 
and \(T(i)\) denotes the duration of the \(i\)-th stage.
\(T(i)\) is treated as an additional control decision variable. Moreover, the system is subject to possibly nonlinear inequality constraints of the form 
\begin{equation}
    c(z(i), u(i))\geq 0, 
    \label{eqn:ineq}
\end{equation}
where \(c:\mathbb R^{n_z}\times\mathbb R^{n_u}
\rightarrow\mathbb R^{n_c}\).
We assume that the admissible control inputs belong to a compact set \(\mathbb U\subset\mathbb R^{n_u}\) and, for notational simplicity, the corresponding input bounds are included among the components of constraint~\eqref{eqn:ineq}. The variable stage duration satisfies \(T\in[T_{\min},T_{\max}]\), with \(0<T_{\min}<T_{\max}<\infty\).
Additionally, \(f\) and \(c\) are assumed to be twice continuously differentiable
on their admissible domains. 
Let \(N_{\mathrm L}\) denote the number of
discretization steps used to describe the full race, and let \(z_{\mathrm s}\) denote the initial state. Moreover, we define
\begin{equation}
    \mathbb Z_{\mathrm f} :=
    \left\{ z\in\mathbb R^{n_z}
        \,\middle|\,
        \phi_{\mathrm f}(z)\geq 0
    \right\}, \nonumber
    \label{eqn:race_terminal_set}
\end{equation}
where \(\phi_{\mathrm f}\) encodes the race-completion condition, e.g., crossing the finish line after the desired race distance or number of laps. 
Following the time-minimization formulation in~\cite{arrizabalaga2026universal}, we define this long-horizon time-optimal control problem that describes the complete race: 
\begin{subequations}
\begin{align}
    \min_{\mathbf{z},\mathbf{u},\mathbf{T}} \quad &\sum_{j=0}^{N_{\mathrm{L}}-1} T_j \label{eqn:long_hor_time_problem:cost} \\
    \textrm{s.t.} \quad 
    &z_0 = z_\mathrm{s}, \label{eqn:long_hor_time_problem:init_state} \\
    &z_{j+1} = f(z_j,u_j,T_j), && j\in\mathbb{I}_0^{N_{\mathrm{L}}-1},\label{eqn:long_hor_time_problem:dyn} \\
    &c(z_j,u_j )\geq 0, && j\in\mathbb{I}_0^{
   N_{\mathrm{L}}-1}, \label{eqn:long_hor_time_problem:track_eq} \\
   &T_{\mathrm{min}} \leq T_j \leq T_{\mathrm{max}}, && j\in\mathbb{I}_0^{
   N_{\mathrm{L}}-1}, \label{eqn:long_hor_time_problem:T_constr}
   \\ &z_{N_{\mathrm L}}\in \mathbb Z_{\mathrm f}. \label{eqn:long_hor_time_problem:term_state}
\end{align}%
\label{eqn:long_hor_time_problem}%
\end{subequations}%
where $\mathbf{z} := (z_0, \ldots, z_{N_\mathrm{L}})$, $\mathbf{u} := (u_0, \ldots, u_{N_\mathrm{L}-1})$, $\mathbf{T} := (T_0, \ldots, T_{N_\mathrm{L}-1})$.
Problem \eqref{eqn:long_hor_time_problem} minimizes the sum of the discretization steps, 
and therefore the total race duration. Each variable time-step \(T_j\) is constrained by a lower bound, which prevents degenerate zero-duration intervals, and by an upper bound, 
which limits the spatial distance between consecutive nodes, preventing the generation of infeasible trajectories, such as corner-cutting ones.
Problem~\eqref{eqn:long_hor_time_problem} provides a description of the complete racing task, but its horizon can be very long for a multi-lap race, and therefore repeatedly solving such an optimization problem online in a receding-horizon fashion would be computationally impractical.

For sufficiently long multi-lap races on a fixed track, we observe that, away
from the initial and terminal transients of the race, the optimal solution rapidly approaches a repetitive behavior along the track. Therefore, most of the race is well described by a periodic time-optimal orbit,
while the beginning and end of the race account for comparatively short transient portions.

This observation motivates the replacement of the long-horizon description of the full race by a shorter periodic optimal control problem, that captures one period of the repetitive behavior, corresponding to one lap in the racing application considered here.  
The periodic formulation introduced next is therefore not a separate control objective, but a simplified representation of the average behavior of the full-race Problem~\eqref{eqn:long_hor_time_problem}.
Once the periodic orbit is computed offline, it is used to formulate substantially shorter receding-horizon controllers for online operations. In particular, this
restriction to periodic operations, enables the construction of a periodic TMPC that locally reproduces the feedback behavior of the EMPC. 
 
\section{Periodic Time-Optimal Control} 
\label{sec:time_opt_per}
We now formalize the repetitive operating behavior identified in the previous section by considering a periodic time-optimal control problem for the generic system~\eqref{eqn:system_dt}.
We consider that one period of the operation is represented by \(P\) discretization steps and that the terminal state is related to the initial state through a periodicity constraint. The Periodic Time-Optimal Control Problem (PTOCP) is formulated as
\begin{subequations}
\begin{align}
    \min_{\mathbf z,\mathbf u,\mathbf T}\quad
    &\sum_{j=0}^{P-1}T_j
    \label{eqn:periodic_ocp:cost}\\
    \text{s.t.}\quad
    &z_{j+1}=f(z_j,u_j,T_j),
    &&j\in\mathbb{I}_0^{P-2}, \label{eqn:periodic_ocp:dyn}\\ 
    &z_0=f(z_{P-1},u_{P-1},T_{P-1}),\label{eqn:periodic_ocp:period_constr}\\
    &c(z_j,u_j)\geq 0,
    &&j\in\mathbb{I}_0^{P-1}, \label{eqn:periodic_ocp:ineq}\\
    &T_\mathrm{min} \leq T_j \leq T_\mathrm{max},
    &&j\in\mathbb{I}_0^{P-1}, \label{eqn:periodic_ocp:time_step}
\end{align}%
\label{eqn:periodic_ocp}%
\end{subequations}
where constraint~\eqref{eqn:periodic_ocp:period_constr} imposes periodicity of the optimal solution. 
We denote the solution of the PTOCP~\eqref{eqn:periodic_ocp} by
\begin{equation}
    (z^\star_j, u^\star_j, T_j^\star), \quad j\in \mathbb{I}_0^{P-1},
    \label{eqn:periodic_ocp_sol}
\end{equation}
and extend it periodically by defining, for any integer \(a\geq0\),
\begin{equation}
    z_a^\star := z^\star_{[a]_P},\qquad
    u_a^\star := u^\star_{[a]_P},\qquad
    T_a^\star := T^\star_{[a]_P}. \nonumber
\end{equation}
We refer to this periodic solution as the Periodic Time-Optimal Orbit (PTOO).
\subsection{Economic MPC for Periodic Operation}
The periodic nonlinear EMPC problem is defined as
\begin{subequations}
\begin{align}
    \min_{\mathbf z,\mathbf u,\mathbf T}\quad
    &\sum_{k=0}^{N-1} T_k \label{eqn:periodic_empc:cost}\\
    \text{s.t.}\quad
    &z_0=z(i),    \label{eqn:periodic_empc:init}\\ &z_{k+1}=f(z_k,u_k,T_k),&&k\in\mathbb{I}_0^{N-1}, \label{eqn:periodic_empc:dyn}\\
    &c(z_k,u_k)\geq0,
    &&k\in\mathbb{I}_0^{N-1}, \label{eqn:periodic_empc:ineq}\\
    &T_\mathrm{min} \leq T_k \leq T_\mathrm{max} , &&k\in\mathbb{I}_0^{N-1}, \label{eqn:periodic_empc:time}\\
    &z_N=z^\star_{[i+N]_P}. \label{eqn:periodic_empc:terminal}
\end{align}%
\label{eqn:periodic_empc}%
\end{subequations} 
At iteration \(i\), the periodic phase is given by \([i]_P\), and the terminal reference is selected \(N\) stages ahead along the periodic solution. 
MPC scheme~\eqref{eqn:periodic_empc} represents the most direct receding-horizon formulation of the periodic time-optimal objective, since its stage cost directly minimizes the predicted elapsed time. However, the economic stage cost does not have the standard least-squares structure commonly used in TMPC. 
While stability of periodic EMPC can be established under periodic strict dissipativity and additional regularity assumptions \cite{zanon2016periodic}, verifying such conditions is generally nontrivial. Moreover, the economic cost does not directly lend itself to standard Hessian approximations. We therefore introduce next a quadratic TMPC formulation whose feedback law locally approximates that of the periodic EMPC \eqref{eqn:periodic_empc} around the optimal periodic solution.
\subsection{Locally Equivalent Periodic Tuned-Tracking MPC}
In the following, we introduce a TMPC scheme in which the quadratic stage cost is tuned according to the procedure defined in \cite{zanon2017periodic}. 
The nonlinear TMPC scheme is defined as
\begin{subequations}
\begin{align}
    \min_{\mathbf{z}, \mathbf{u}, \mathbf{T}} \ \  & \sum_{k = 0}^{N-1} \left( \frac{1}{2}
   \Tilde{v}_k^\top 
    H_{[i+k]_P} 
    \Tilde{v}_k + 
    q_{[i+k]_P}^{\top} 
    \Tilde{v}_k \right)  \label{eqn:pdnmpc:cost} \\  
    \text{s.t.} \quad 
    & \eqref{eqn:periodic_empc:init}-\eqref{eqn:periodic_empc:terminal}.
\end{align}%
\label{eqn:pdnmpc}%
\end{subequations}%
The only difference between this scheme and the economic one~\eqref{eqn:periodic_empc} lies in the quadratic stage cost~\eqref{eqn:pdnmpc:cost}, where the variable vector $\Tilde{v}_k$, at a generic stage $k$, is defined as follows:
\begin{align}
\Tilde{v}_k \coloneqq
\begin{bmatrix}
    \Tilde{z}_k \\
    \Tilde{u}_k \\
    \Tilde{T}_k
\end{bmatrix} \coloneqq 
    \begin{bmatrix} 
        z_k - z^\star_{[i+k]_P} \\ 
        u_k - u^\star_{[i+k]_P} \\ 
        T_k - T^\star_{[i+k]_P} 
    \end{bmatrix}.
    \nonumber
\label{eqn:ver_vec_trackcost}
\end{align}%
Here, \(z_{[i+k]_P}^\star\), \(u_{[i+k]_P}^\star\), and \(T_{[i+k]_P}^\star\) denote the periodically extended reference points obtained from the offline PTOO solution \eqref{eqn:periodic_ocp_sol}, shifted online according to the current phase~\([i]_P\). The choice of the cost matrices is crucial for enabling the TMPC scheme to approximate the desired economic time-optimal performance. 
The tuning procedure in~\cite{zanon2017periodic} yields
\(P\)-periodic sequences
\( \{H_j\}_{j=0}^{P-1} \) and \(\{q_j\}_{j=0}^{P-1} \), 
where \(H_j \succ 0\) for all
\(j\in\mathbb I_0^{P-1}\). 
These matrix and vector sequences are
chosen so that the TMPC locally reproduces the feedback law of the periodic EMPC.
To state this property, let
\[
    \kappa_{[i]_P}^{\mathrm E}(z(i))
    \coloneqq
    \begin{bmatrix}
        u_{0|i}^{\mathrm E} \\
        T_{0|i}^{\mathrm E}
    \end{bmatrix},
    \qquad
    \kappa_{[i]_P}^{\mathrm T}(z(i))
    \coloneqq
    \begin{bmatrix}
        u_{0|i}^{\mathrm T} \\
        T_{0|i}^{\mathrm T}
    \end{bmatrix},
\]
denote the first optimal input-duration pairs of the EMPC and of the tuned TMPC at iteration \(i\),
respectively. Under the standard regularity assumptions of~\cite[Theorem~3]{zanon2017periodic}, the two feedback laws are locally first-order equivalent along the periodic orbit, i.e.:
\begin{equation}
    \left\|
        \kappa_{[i]_P}^{\mathrm T}(z(i)) -
        \kappa_{[i]_P}^{\mathrm E}(z(i))
    \right\|
    =
    \mathcal{O}\!\left(
        \left\| z(i)-z^\star_{[i]_P}\right\|^2
    \right).
    \label{eqn:local_equivalence_main}
\end{equation}

\subsection{Recursive Feasibility and Stability Properties}
The terminal constraint yields the following recursive feasibility property for the considered MPC schemes.
\begin{proposition}[Recursive feasibility]
\label{prop:recursive_feasibility}
The closed-loop schemes associated with the periodic EMPC~\eqref{eqn:periodic_empc} and
TMPC~\eqref{eqn:pdnmpc} are recursively feasible.
\end{proposition}

\begin{proof}
Let \( \{z_{k|i}^{\circ}\}_{k=0}^{N}\) and \( \{u_{k|i}^{\circ},T_{k|i}^{\circ}\}_{k=0}^{N-1}\) be a feasible predicted solution at iteration \(i\). Under the closed-loop operation of \eqref{eqn:system_dt}, applying \((u_{0|i}^{\circ},T_{0|i}^{\circ})\), yields \(z(i+1)=z_{1|i}^{\circ}\). A feasible candidate at iteration \(i+1\) is obtained by shifting the previous sequence and appending the periodic reference pair:
\[
    \bar u_{k|i+1}=u_{k+1|i}^{\circ}, \quad
    \bar T_{k|i+1}=T_{k+1|i}^{\circ},
    \quad k\in\mathbb I_0^{N-2},
\]
\[
    \bar u_{N-1|i+1}=u^\star_{[i+N]_P}, \qquad
    \bar T_{N-1|i+1}=T^\star_{[i+N]_P}.
\]
Since \(z_{N|i}^{\circ}=z^\star_{[i+N]_P}\), the appended step satisfies
\[
    \bar z_{N|i+1}
    =
    f(z^\star_{[i+N]_P},
      u^\star_{[i+N]_P},
      T^\star_{[i+N]_P})
    =
    z^\star_{[i+N+1]_P}.
\]
Thus, the shifted sequence satisfies the dynamics, constraints, and terminal equality at iteration \(i+1\). 
\end{proof}

For TMPC, we state the local stability property in phase-dependent deviation coordinates.

\begin{proposition}[Asymptotic stability of the TMPC]
\label{prop:tmpc_stability}
The PTOO is locally asymptotically stable for system~\eqref{eqn:system_dt} under the TMPC policy defined by~\eqref{eqn:pdnmpc}, provided that the weak controllability condition in~\cite[Assumption~2.37]{rawlings2017model} holds uniformly over the periodic phases.
\end{proposition}

\begin{proof}
Let us define the deviation coordinate \( e(i)\coloneqq z(i)-z^\star_{[i]_P}\).
Then, the PTOO corresponds to the origin of a \(P\)-periodic time-varying system. The terminal equality becomes \(e_N=0\).

Since \( f(z_j^\star,u_j^\star,T_j^\star)= z^\star_{[j+1]_P} \) for every phase \(j\),
zero state and input deviations yield zero next-state deviation. Hence, the origin is an equilibrium of the deviation dynamics at every phase, as required in the terminal equality case in~\cite[Sec.~2.5.6]{rawlings2017model}.

Moreover, by construction of the tuned TMPC, its stage cost satisfies the positive-definite condition in~\cite[Assumption~2.33(b)]{rawlings2017model}. Together with the continuity and input-set compactness conditions, and the weak-controllability assumption, the necessary conditions of ~\cite[Theorem~2.39]{rawlings2017model} are satisfied, which proves the result.
\end{proof}

\begin{remark}[Positive-definite tracking cost]
\label{rem:positive_definite_tracking_cost}
Since the TMPC stage cost contains the linear term \(q_j^\top\tilde v\), the condition \(H_j\succ0\) alone does not imply the positive-definiteness condition required by \cite[Assumption~2.33(b)]{rawlings2017model}. 
Positive definiteness is established by noticing that the linear contribution is nonnegative along first-order feasible directions~\cite[Lemma~5]{zanon2016tracking}. 
\end{remark}

\section{Autonomous Racing Implementation and Validation}
\label{sec:aut_racing}
In this section, we specialize the previously defined periodic time-optimal control framework to autonomous racing on a known fixed track. The hardware experiments are also shown in the accompanying video. 
 
\subsection{Vehicle Dynamics and Track Boundaries}
In the following, we consider the continuous-time dynamic bicycle model in \cite{rajamani2006vehicle}, described by the following
differential equations
\begin{align*}
    \dot{X}   &= v_\mathrm{x} \cos(\psi) - v_\mathrm{y} \sin(\psi), \nonumber  \\
    \dot{Y}   &= v_\mathrm{x} \sin(\psi) + v_\mathrm{y} \cos(\psi), \nonumber \\
    \dot{\psi} &= \omega, \nonumber \\
    \dot{v}_\mathrm{x} &= \frac{1}{m}\left(F_\mathrm{x} - F_{\mathrm{y},\mathrm{f}}\sin(\delta) + m v_\mathrm{y} \omega \right), \nonumber \\
    \dot{v}_\mathrm{y} &= \frac{1}{m}\left(F_{\mathrm{y},\mathrm{r}} + F_{\mathrm{y},\mathrm{f}}\cos(\delta) - m v_\mathrm{x} \omega \right), \nonumber \\
    \dot{\omega}   &= \frac{1}{I_\mathrm{z}}\left(F_{\mathrm{y},\mathrm{f}} l_\mathrm{f} \cos(\delta) - F_{\mathrm{y},\mathrm{r}} l_\mathrm{r}\right), \nonumber
\end{align*}%
where \( X \) and \( Y \) denote the vehicle's Center of Mass (CoM) position in the global plane, \( \psi \) is the yaw angle, \( v_\mathrm{x} \) and \( v_\mathrm{y} \) are the longitudinal and lateral velocity components expressed in the body-fixed frame and \( \omega \) is the yaw rate.
The car is controlled via the driving command throttle \(\tau\) and the front wheel steering angle \(\delta\). The physical and geometric parameters of the model are as follows: \(l_\mathrm{f}\) and \(l_\mathrm{r}\) are the distances from the CoM to the front and rear axle, respectively; \(m\) is the vehicle mass; \(I_\mathrm{z}\) is the yaw moment of inertia about the vertical axis passing through the CoM. 

In the previous equations, we have the lateral forces defined through the Pacejka tire model: 
\begin{align}
    F_{\mathrm{y},\mathrm{r}} &= D_\mathrm{r}\sin(C_\mathrm{r}\arctan(B_\mathrm{r}\alpha_\mathrm{r} )), \nonumber  \\
    F_{\mathrm{y},\mathrm{f}} &= D_\mathrm{f}\sin(C_\mathrm{f}\arctan(B_\mathrm{f}\alpha_\mathrm{f} )),   \nonumber
\end{align}%
where $D_{\mathrm{r}}$,$C_{\mathrm{r}}$,$B_{\mathrm{r}}$,$D_{\mathrm{f}}$,$C_{\mathrm{f}}$ and $B_{\mathrm{f}}$ are parameters. The front and rear slip angles, denoted by  $\alpha_\mathrm{f}$ and $\alpha_\mathrm{r}$, are the angles between the direction in which the wheels are pointing and the actual velocity vector of the wheels. They are defined as
\begin{align}
    \alpha_\mathrm{f} &= \arctan\frac{v_\mathrm{y}+ l_\mathrm{f}\omega}{v_\mathrm{x}} - \delta, \quad    
    \alpha_\mathrm{r} = \arctan\frac{v_\mathrm{y}- l_\mathrm{r}\omega}{v_\mathrm{x}}  . \nonumber
\end{align}%
The longitudinal force is defined by: 
\begin{align}
    F_\mathrm{x}  &= (C_{\mathrm{m},0} - C_{\mathrm{m},1}v_\mathrm{x})\tau -C_{\mathrm{d},0} -C_{\mathrm{d},1}v_\mathrm{x} - C_{\mathrm{d},2}v_\mathrm{x}^2, \nonumber 
\end{align}%
where \(C_{\mathrm{m},0}\), \(C_{\mathrm{m},1}\), \(C_{\mathrm{d},0}\), \(C_{\mathrm{d},1}\) and \(C_{\mathrm{d},2}\) are parameters.
This formulation captures the nonlinear relationship between slip angles and lateral tire forces, which is essential for accurately describing the vehicle dynamics under high lateral accelerations.

In this work, the track boundaries are enforced, at each prediction stage \(k\), through the following representation: 
\begin{align}
    h_k(X_k,Y_k) := (X_k - X_k^{\mathrm{c}})^2 + (Y_k - Y_k^{\mathrm{c}})^2 \leq \rho^2,
    \nonumber
    \label{eqn:track_constr}
\end{align}%
where \((X_k^{\mathrm{c}}, Y_k^{\mathrm{c}})\) denotes the reference point on the track centerline associated with stage \(k\), assumed to be known and selected in advance based on the initial guess provided to the solver. The parameter \( \rho \) depends on the track width, the vehicle dimensions, and possibly an additional safety margin. Therefore, this inequality defines the maximum admissible distance of the vehicle position \((X_k, Y_k)\) from the centerline reference point at stage \(k\).
In particular, the constraint enforces the vehicle to remain within a circle of radius \(\rho\) centered at the corresponding track centerline point.
This representation provides a conservative approximation of the admissible track region. Note that this arbitrary choice can be replaced with any differentiable formulation.

The actuation of the vehicle is performed by the throttle command \(\tau\) and the steering angle \(\delta\). Both these quantities are included as additional states, and their rate dynamics are the actual control variables in the optimization problem. 
The resulting state and input vectors are defined as 
\begin{equation}
    z = [X,\, Y,\, \psi,\, v_{\mathrm{x}},\, v_{\mathrm{y}},\, \omega,\tau, \delta]^\top, 
    \quad 
    u = [u_\tau,\,u_\delta]^\top.
    \nonumber
\end{equation}%
with 
\(
   u_\tau= \dot{\tau},
  \) and \(  u_\delta =\dot{\delta}.
\)
The control inputs are assumed piecewise constant over each variable stage duration \(T_k\).  
The continuous-time dynamics are discretized using the fourth-order Runge-Kutta (RK4) method, using the variable stage duration $T_k$. 
The resulting discrete-time dynamics define the map \(f(z_k,u_k,T_k)\) defined in \eqref{eqn:system_dt}. 

\subsection{Periodic Time-Optimal Racing Problem}
\label{sec:PTOCP Formulation and Solution}
\begin{figure}
\centering
\begin{subfigure}{1.00\columnwidth}
    \centering
    \includegraphics[width=1.00\columnwidth]{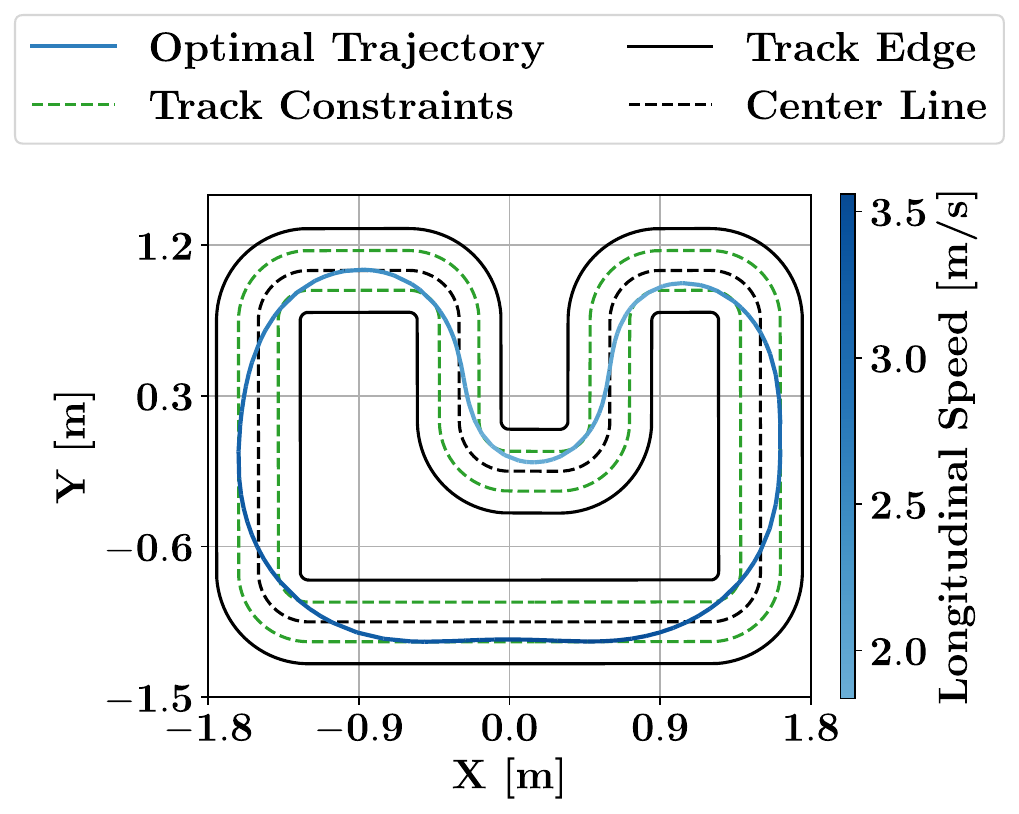}
    \caption{Vehicle positions along the PTOO. The track is shown in black, the centerline as a black dashed line, the track-boundary constraints as green dashed lines, and the discrete PTOO in blue.}
    \label{Fig:ptocp_a}
\end{subfigure}

\vspace{0.25cm}

\begin{subfigure}{0.49\columnwidth}
    \centering
    \includegraphics[width=\linewidth]{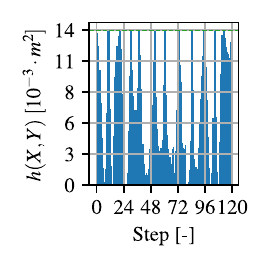}
    \caption{Track-boundary values along the optimal orbit.}
    \label{Fig:ptocp_b}
\end{subfigure}
\hfill
\begin{subfigure}{0.49\columnwidth}
    \centering
    \includegraphics[width=\columnwidth]{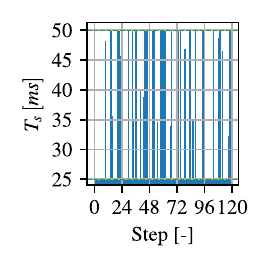}
    \caption{Optimized stage durations along the optimal orbit.}
    \label{Fig:ptocp_c}
\end{subfigure}

\caption{PTOCP solution for \(\gamma=10^{-3}\), used in the simulation experiments: vehicle positions along the PTOO, track-boundary constraint values, and optimized stage durations.}
\label{Fig:ptocp}

\end{figure}

Starting from the general PTOCP~\eqref{eqn:periodic_ocp}, we define the following PTOCP for this autonomous racing application: 
\begin{subequations}
\begin{alignat}{2}
\min_{\mathbf{z},\mathbf{u},\mathbf{T}} \quad
& \sum_{j=0}^{P-1}
  \left( T_j + \gamma\,u_{\tau,j}^2
      + \gamma\,u_{\delta, j}^2 \right)
\label{eqn:pocp:cost}
\\[6pt] \text{s.t.}\quad
& z_{j+1} = f(z_j,u_j,T_j),
&\;& j\in\mathbb{I}_0^{P-2},
\label{eqn:pocp:dyn}
\\ & z_0 + e_\psi = f(z_{P-1},u_{P-1},T_{P-1}), \label{eqn:pocp:init_dyn}
\\ & h_j(z_j) \leq \rho^2,
&& j\in\mathbb{I}_0^{P-1}, \label{eqn:pocp:track_ineq}
\\ & (z_j,u_j) \in \mathbb{Z}\times\mathbb{U},
&& j\in\mathbb{I}_0^{P-1},
\label{eqn:pocp:bounds} \\
& T_{\mathrm{min}} \leq T_j \leq T_{\mathrm{max}}, && j\in\mathbb{I}_0^{P-1}, \label{eqn:pocp:T}
\end{alignat}%
\label{eqn:pocp}%
\end{subequations}%
where $e_{\psi} := [0,\,0,\,2\pi,\,0,\,0,\,0,\,0,\,0]^\top$.
Constraint~\eqref{eqn:pocp:init_dyn} imposes periodic consistency between the final and initial states, while requiring a yaw angle increment equal to \(2\pi\), since it is represented as an unwrapped variable. All the remaining states are required to match after one period. The combination of this condition, which imposes a closed motion with a full rotation of the system, together with the track constraints associated with a sequence of centerline reference points, guarantees that a closed orbit along the track is performed.  
The stage cost~\eqref{eqn:pocp:cost} includes quadratic regularization terms on the inputs \(u_\tau\) and \(u_\delta\). Besides improving the numerical conditioning of the PTOCP and of the subsequent tracking-cost construction, the regularization weight \(\gamma\) affects the resulting PTOO. Table~\ref{tab:gamma_ptoo} reports the optimal lap times obtained for the values considered in this work.
\begin{table}[t]
    \centering
    \caption{Effect of the input regularization on the PTOO lap time.}
    \label{tab:gamma_ptoo}
    \setlength{\tabcolsep}{4pt}
    \begin{tabular}{c c c c}
        \toprule
        \(\gamma\) & \(0\) & \(10^{-3}\) & \(10^{-2}\) \\
        \midrule
        Optimal lap time [s] & \(3.941\) & \(4.001\) & \(4.311\) \\
        \bottomrule
    \end{tabular}
\end{table}
The value \(\gamma=10^{-3}\) is used in simulation to limit the influence of the regularization on the time-optimal solution. The hardware experiments use \(\gamma=10^{-2}\), as the stronger input regularization is used to obtain sufficiently smooth steering commands for reliable experimental operation.
Constraints~\eqref{eqn:pocp:bounds} define the bound constraints for states and inputs. Moreover, the variable step \(T_j\) is constrained by \(T_{\min}=25\,\mathrm{ms}\) and \(T_{\max}=50\,\mathrm{ms}\).
PTOCP~\eqref{eqn:pocp} is implemented using CasADi~\cite{andersson2018casadi} with \(P=120\) discretization stages.
\cref{Fig:ptocp} shows the vehicle positions along the PTOO obtained with \(\gamma=10^{-3}\) and used in simulation, together with the corresponding track-boundary constraint values and optimized stage durations. The hardware experiments use the PTOO computed with \(\gamma=10^{-2}\), which is not shown here.

\subsection{Online Controllers}
\label{subsec:controllers_comparison}

We compare three MPC schemes in both simulation and hardware experiments. All these controllers are subject to the track and bound constraints of the PTOCP~\eqref{eqn:pocp}. The first scheme is the periodic EMPC~\eqref{eqn:periodic_empc},
the second one is the tuned TMPC~\eqref{eqn:pdnmpc}.
For a real-time implementation of these two MPC schemes, we adopt the soft-constrained version of the corresponding MPC problems. 
Let
\(
\boldsymbol{\xi}
:=
(\mathbf z,\mathbf u,\mathbf T,
\boldsymbol{\epsilon},
\epsilon^{\mathrm{t}}_N),
\)
the implemented MPC scheme is
\begin{subequations}
     \begin{alignat}{2}
\min_{\boldsymbol{\xi}} \  &
        \sum_{k=0}^{N-1} (
        \ell^\triangle_k(\xi_k)
        + \varrho_1 \epsilon_k
        + \varrho_2 \epsilon_k^2
        )
        +
        \varrho_{\mathrm{t}} \|\epsilon_N^{\mathrm{t}}\|_1
        \nonumber 
        \\
        \text{s.t.} \
        & z_0 = \hat z(i) ,
        \nonumber
        \\
        & z_{k+1} = f(z_k,u_k,T_k), &\;& k\in\mathbb{I}_0^{N-1}, 
        \nonumber
        \\ &  h_k(z_k) - \rho^2 \leq \epsilon_k, && k\in\mathbb{I}_0^{N-1},
        \nonumber
        \\ &(z_k,u_k) \in \mathbb{Z} \times \mathbb{U}, &&  k\in\mathbb{I}_0^{N-1}, 
        \nonumber 
        \\
        &\epsilon_k \geq 0, && k\in\mathbb{I}_0^{N-1}, 
        \nonumber 
        \\
       &T_{\mathrm{min}} \leq  T_k \leq T_{\mathrm{max}}, && k\in\mathbb{I}_0^{N-1}, 
       \nonumber
       \\
        & -\epsilon_N^{\mathrm{t}}
        \leq
        z_N - z^{\star}_{[j_i + N]_P}
        \leq \epsilon_N^{\mathrm{t}},
        \nonumber
        \\
        & \epsilon_N^{\mathrm{t}} \geq 0.  \nonumber
\label{eqn:mpc_scheme_implementation:eps_term} 
    \end{alignat}%
\label{eqn:mpc_scheme_implementation}%
\end{subequations}%
Here, \(\hat z(i)\) is the measured/estimated state, and \(\triangle\in\{\mathrm E,\mathrm T\}\). 
At time \(i\), the phase index is selected as the PTOO node closest to the current vehicle position \((\hat X(i), \hat Y(i)) \),
\begin{equation}
    j_i =
    \arg\min_{j\in\mathbb I_0^{P-1}}
    \left\|
    \begin{bmatrix}
        \hat X(i) - X_j^{\star} \\
        \hat Y(i) - Y_j^{\star}
    \end{bmatrix}
    \right\|_2^2.
    \nonumber
    \label{eqn:implementation_alignment_index}
\end{equation} 
For the EMPC, \(\ell_k^{\mathrm E}\) is the regularized time-optimal stage cost in~\eqref{eqn:pocp:cost}; for the TMPC, \(\ell_k^{\mathrm T}\) is the quadratic tracking stage cost in~\eqref{eqn:pdnmpc:cost}, obtained from the economic cost~\eqref{eqn:pocp:cost} through the tuning procedure~\cite{zanon2017periodic}, briefly summarized in the \hyperref[app:tuning_procedure]{Appendix}.

As a baseline, we also consider an MPCC formulation. In contrast to EMPC and TMPC schemes, the MPCC uses a fixed sampling time \(T_s\), and it encourages fast motion by maximizing the progress of the system along the reference path. The progress variable \(\theta_k\) augments the vehicle state, with integrator dynamics \( \theta_{k+1} = \theta_k + T_s \nu_k\),
where \(\nu_k\geq0\) denotes the predicted progress rate along the geometric reference path.
Let
\( p^{\mathrm{ref}}(\theta) =
    \begin{bmatrix}
        X^{\mathrm{ref}}(\theta) &
        Y^{\mathrm{ref}}(\theta)
    \end{bmatrix}^{\top}
\)
denote the reference path obtained from the position components of the PTOO, and let \(\Phi(\theta)\) denote its local orientation.
For \(p_k=[X_k,Y_k]^\top\), the lag and contouring errors are defined as
\begin{equation}
\begin{bmatrix}
    \varepsilon_{l,k}\\
    \varepsilon_{c,k}
\end{bmatrix} =
\begin{bmatrix}
    -\cos\Phi(\theta_k) & -\sin\Phi(\theta_k)\\
     \sin\Phi(\theta_k) & -\cos\Phi(\theta_k)
\end{bmatrix}
\left( p_k-p^{\mathrm{ref}}(\theta_k) \right).
\nonumber
\end{equation}
The lag error approximates the deviation along the path tangent, whereas the contouring error represents the deviation orthogonal to the path. 
The MPCC stage cost is
\begin{equation}
    \ell_k^{\mathrm{MPCC}} := \varepsilon_k^\top Q\varepsilon_k -q_{\theta}\theta_k +u_k^\top R u_k+R_\nu \nu_k^2, \qquad \varepsilon_k=
    \begin{bmatrix}
        \varepsilon_{l,k}\\
        \varepsilon_{c,k}
    \end{bmatrix},
    \nonumber
\end{equation}
where \(Q\), \(q_{\theta}\), \(R\) and \(R_{\nu}\) are tuning weights.
The MPCC is subject to the same vehicle, track, state, and input constraints considered for the EMPC and TMPC. For further details on the MPCC formulation, we refer to~\cite{liniger2015optimization,frohlich2021model}.
It is important to note that, unlike the TMPC, the considered MPCC does not track the full state given by the PTOO. Its objective penalizes geometric contouring and lag errors while rewarding progress, and no terminal constraint or terminal penalty relative to the PTOO is employed in our formulation.
Regarding stability of MPCC, note that even under an additional terminal constraint, convergence of the geometric path-following errors does not, in general, imply convergence of the remaining dynamic states, such as the velocity profiles, to those of the PTOO.

\subsection{Simulation Results}
The simulations are performed using the CRS software framework~\cite{carron2023chronos}, 
considering no model mismatch and noise-free state measurements. All controllers are initialized from the same state, having a longitudinal velocity lower than the corresponding PTOO value, and each simulation is run for approximately two laps. For the EMPC and TMPC, we use \(\gamma=10^{-3}\), corresponding to a PTOO lap time of \(\approx 4.001\,\mathrm{s}\).

\begin{figure*}[t]
\centering
\includegraphics[width=\textwidth]{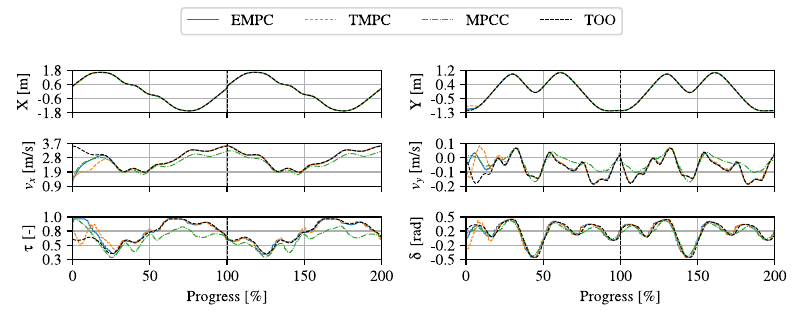}
\caption{Simulation comparison of EMPC, TMPC, and MPCC against the PTOO, with state and input trajectories reported as functions of lap progress during the initial transient from the common initial condition and the subsequent lap. }
\label{Fig:sim_perfect_model_state_trajectories}
\end{figure*}

The MPC schemes are solved using acados~\cite{verschueren2022acados}, with prediction horizon \(N=40\), employing the Sequential Quadratic Programming
Real-Time Iteration (SQP-RTI) scheme.
At each MPC update, three consecutive SQP-RTI steps are performed.
After each step, the centerline reference points defining the track constraints are updated based on the latest predicted trajectory.
The MPCC scheme uses a fixed sampling time \(T_\mathrm{s}=33\ \mathrm{ms}\) and the same cost weights adopted in the hardware experiments. 
In~\cref{Fig:sim_perfect_model_state_trajectories}, the closed-loop trajectories of the EMPC, the 
TMPC, and the MPCC are compared with the PTOO as functions of the lap progress. 
During the initial transient, the controllers exhibit different trajectories compared to those of the PTOO, with first lap times of \(4.293\,\mathrm{s}\), \(4.467\,\mathrm{s}\), and \(4.527\,\mathrm{s}\) for the EMPC, TMPC, and MPCC, respectively. 

The EMPC and TMPC progressively approach the PTOO and achieve second lap times of \(4.020\,\mathrm{s}\) for both controllers. In contrast, the MPCC follows the geometric racing line but converges to different dynamic and input profiles, particularly in the throttle signal, resulting in a second-lap time of \(4.336\,\mathrm{s}\).
Hence, under perfect model knowledge, the EMPC and tuned TMPC closely reproduce the PTOO behavior, whereas the MPCC exhibits a larger steady-state performance gap. Moreover, while the TMPC weights are obtained systematically from the economic formulation, the MPCC contouring, lag, and progress weights require manual tuning.

\subsection{Hardware Experiments}

\begin{figure}[t]
\vspace{0.2cm}
\centering
\includegraphics[width=1.00\columnwidth]{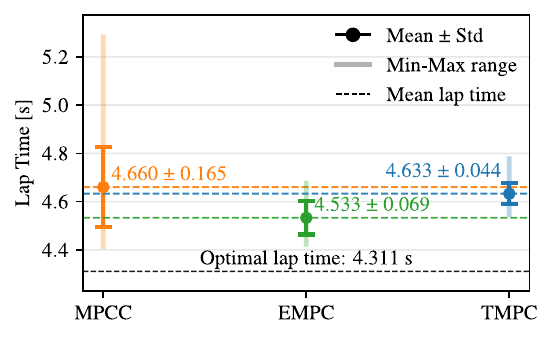}
\caption{Lap-time comparison of the considered MPC schemes on the experimental hardware platform. One experiment of 50 consecutive laps is performed for each controller. The markers indicate the average lap time, while the error bars show the lap-time variability.}
\label{Fig:hardware_lap_time_comparison}
\end{figure}

The hardware experiments are performed using the miniature autonomous racing platform described in~\cite{carron2023chronos}. The MPC controllers run on an external base station computer, which sends the computed control inputs wirelessly to the miniature race car. The vehicle pose is measured by an external motion-capture system using markers mounted on the car. 
All controllers are executed with the same solver configuration used in simulation, performing three consecutive SQP-RTI steps at each MPC update.
For the hardware experiments, the EMPC and TMPC use \(\gamma=10^{-2}\), corresponding to an offline PTOO lap time of \(4.311\,\mathrm{s}\). The stronger input regularization is used to obtain sufficiently smooth steering commands for reliable experimental operation.

The hardware tests consist of 50 consecutive laps for each controller. 
In~\cref{Fig:hardware_lap_time_comparison}, the lap-time distributions of these experiments are reported. All controllers achieve lap times larger than the PTOO lap time. This discrepancy is expected, since hardware experiments are affected by parameter uncertainty, unmodeled tire behavior and measurement noise. In particular, Pacejka parameters are challenging to identify accurately and may vary during a single experiment, for instance, due to changes in tire temperature and contact conditions.
The EMPC achieves the lowest average lap time among the considered controllers, and therefore the best lap-time performance in the considered experimental setting.  
All three controllers require approximately \(9\, \mathrm{ms}\) of optimization time per MPC update on average, confirming their real-time feasibility on the considered hardware platform.
Hence, no clear computational advantage of the TMPC over the EMPC or MPCC is observed in the considered implementation.
The performance gap between the TMPC and EMPC may be partly due to the local, model-based construction of the tuned tracking cost: model mismatch can drive the system away from
the nominal PTOO, where the approximation of the economic objective is less accurate. However, the present experiments do not isolate this effect. 
An advantage of the TMPC over the MPCC is that its cost weights are obtained systematically through the tuning procedure described in the Appendix.  
In contrast, the MPCC weights in the considered implementation are tuned manually, whose selection for near-time-optimal performance can be challenging. Moreover, the MPCC exhibits the largest lap-time variability among the considered controllers, whereas the EMPC and TMPC show comparable variability.
Overall, the hardware experiments indicate that the EMPC provides the best performance.

\section{Conclusions}
\label{sec:conclusions}

This work investigates real-time MPC schemes for periodic time-optimal autonomous racing. Starting from an offline-computed periodic time-optimal orbit, we derive an economic MPC and tracking MPC, whose cost is designed to locally reproduce the economic control law, and we compare them with an MPCC scheme. Under perfect model knowledge, the EMPC and TMPC closely approach the periodic time-optimal behavior, whereas the MPCC exhibits a larger steady-state performance gap. In hardware experiments, the economic MPC achieves the lowest average lap time, while the tracking MPC remains competitive and delivers lap-time variability comparable to the economic controller. The MPCC also achieves fast laps, but requires manual tuning of its cost weights and exhibits the largest lap-time variability.

Future work will focus on learning unmodeled vehicle dynamics to reduce the mismatch between the predictive model and the real system, especially during aggressive high-speed maneuvers.

\appendix
\label{app:tuning_procedure}
This Appendix summarizes the main technical steps that define the tuning procedure described in~\cite{zanon2017periodic}, used to construct the quadratic tracking cost~\eqref{eqn:pdnmpc:cost}. Using the primal-dual solution of PTOCP~\eqref{eqn:pocp}, the goal is to compute \(P\)-periodic sequences
\(\{H_j\}_{j=0}^{P-1}\) and \( \{q_j\}_{j=0}^{P-1} \) with each \(H_j\succ0\), so that the resulting TMPC is locally first-order equivalent to the periodic EMPC around the PTOO, as stated in~\eqref{eqn:local_equivalence_main}.
The first step consists in introducing the auxiliary variable \(s_j\) to reformulate the constraint~\eqref{eqn:pocp:track_ineq}, as the combination of the linear inequality \(s_j\leq 0\) and the equality \(h_j(z_j)-\rho^2=s_j\). This design choice avoids that nonlinear inequalities contribute nonzero terms to the Lagrangian Hessian.
This facilitates the construction of a sequence of positive-definite matrices, see~\cite[Section VII]{zanon2016tracking} for the full details.

The next important step in the tuning procedure consists of defining a \emph{linear rotation} of the economic stage cost using the optimal Lagrange multipliers of the PTOCP~\eqref{eqn:pocp} solution, associated to the equality constraints, after having reformulated the problem with the \(s_j\) variable. 
Let \(\lambda_{j+1}^\star\) denote the optimal Lagrange multiplier associated
with constraint
\( z_{j+1}-f(z_j,u_j,T_j)=0, \)
and let \(\mu_j^\star\) denote the optimal multiplier associated with the
equality track constraint
\( h_j(z_j)-\rho^2-s_j=0\).
The rotated economic stage cost is defined as
\begin{align}
&\bar{\ell}_j^{\mathrm E}(z_j,u_j,T_j,s_j)
:=
\ell_j^{\mathrm E}(z_j,u_j,T_j)
-(\lambda_j^\star)^\top z_j
\nonumber\\
&\qquad +
(\lambda_{j+1}^\star)^\top
f(z_j,u_j,T_j)
-(\mu_j^\star)^\top
\bigl(h_j(z_j)-\rho^2-s_j\bigr).
\nonumber
\label{eq:tuning_rotated_cost}
\end{align}
This cost rotation preserves the primal optimal solution of the original PTOCP, while rendering the multipliers associated with the equality constraints equal to zero. Consequently, together with the \(s_j\) reformulation above, the constraint nonlinearities do not contribute to the Lagrangian Hessian at the PTOO. For further details, we refer to~\cite{diehl2010lyapunov,zanon2016tracking,zanon2017periodic}.
Let us define
\( \eta_j \coloneqq
    \begin{bmatrix}
        z_j^\top &
        u_j^\top &
        T_j &
        s_j \end{bmatrix}^{\top} \), 
then, the Hessian of the Lagrangian with respect to \(\eta_j\), as
\( H_j^{\mathrm E} :=
    \left.
    \nabla_{\eta_j\eta_j}^{2}
    \bar{\ell}_j^{\mathrm E}(\eta_j)
\right|_{\eta_j=\eta_j^\star}.
\)
The sequence of positive-definite Hessian matrices is obtained by finding \(P\)-periodic symmetric matrices
\(\{\delta P_j\}^{P-1}_{j=0}\),
\(\{F_j\}^{P-1}_{j=0}\) and \(\{D_j\}^{P-1}_{j=0}\), by solving the following Semidefinite Programming (SDP) problem 
\begin{align*}
    \min_{\substack{\{\alpha_j\}, \{\beta_j\}, \{\delta P_j\},\\ \{F_j\},\{D_j\}}} \ &  \sum_{j=0}^{P-1} \beta_j-\alpha_j+ \|F_j\|_2 + \|D_j\|_2 \\
    \text{s.t.} \quad & \beta_j I \succeq \, H^{\mathrm{E}}_j 
    + \mathcal{H}_j(\delta P_j, \delta P_{j+1}) 
    + C_{j,\mathcal{A}_{\mathrm{s}}}^\top F_j C_{j,\mathcal{A}_{\mathrm{s}}} \nonumber \\ & \qquad
    + K_j^\top D_j K_j \succeq \alpha_j I,  \qquad 
     j\in \mathbb{I}_0^{P-1} ,
\end{align*}%
where 
\(C_{j,\mathcal A_{\mathrm s}}\) is the Jacobian of the strictly active constraints, $K_j:= \nabla_{\eta_j}(h_j(z_j)-s_j)$ is the Jacobian of the equality defining the slack, and
\begin{equation}
\mathcal H_j(\delta P_j, \delta P_{j+1}) :=
\begin{bmatrix}
A_j^\top\delta P_{j+1}A_j-\delta P_j
& A_j^\top\delta P_{j+1}\bar B_j
\\ \bar B_j^\top\delta P_{j+1}A_j
& \bar B_j^\top\delta P_{j+1}\bar B_j
\end{bmatrix},
\nonumber
\end{equation}
with
\( A_j \coloneqq
    \left.\nabla_z f(z,u,T)\right|_{(z_j^\star,u_j^\star,T_j^\star)} \)
and
\[ \bar B_j
    =:
    [
        \left.\nabla_u f(z,u,T)\right|_{(z_j^\star,u_j^\star,T_j^\star)},
        \ 
        \left.\nabla_T f(z,u,T)\right|_{(z_j^\star,u_j^\star,T_j^\star)},
        \
        0
    ]. \]
Vectors $\alpha$ and $\beta$ are introduced to minimize the condition number of the Hessian matrix sequence.
The linear term \(q_j\) corresponds to the gradient of the rotated stage cost, evaluated with the primal-dual solution of the PTOCP.

\bibliographystyle{IEEEtran}
\bibliography{my_bib}

\end{document}